\documentclass[conference,letterpaper]{IEEEtran}
\usepackage[utf8]{inputenc}
\usepackage[T1]{fontenc}
\usepackage{cite}
\usepackage[cmex10]{amsmath}
\usepackage{amssymb,graphicx,booktabs,url}
\newtheorem{theorem}{Theorem}
\newtheorem{corollary}{Corollary}

\usepackage{algorithm}
\usepackage{algpseudocode}

\makeatletter\let\tableinput\@@input\makeatother
\begin{document}
\title{Adaptive Sison--Glaz Confidence Intervals\\for Multinomial Proportions}
\author{\IEEEauthorblockN{Amichai Painsky}
\IEEEauthorblockA{School of Industrial Engineering\\
Department of Statistics and Operations Research\\
Tel Aviv University, Israel\\
Email: amichaip@tauex.tau.ac.il}
\and
\IEEEauthorblockN{Ariel Gilberg}
\IEEEauthorblockA{Department of Statistics and Operations Research\\
Tel Aviv University, Israel\\
Email: arielgilberg@mail.tau.ac.il}}
\maketitle

\begin{abstract}
Consider a finite sample from an unknown discrete distribution.
Inferring the underlying multinomial parameters is a fundamental
problem in statistics, information theory, and related fields.
A common approach is to construct simultaneous confidence
intervals for all parameters. The popular Sison--Glaz (SG)
scheme assigns intervals of equal length to all symbols,
regardless of their empirical frequencies.
In this work, we introduce adaptive SG, a generalization in which the
interval length of each symbol is proportional to its
estimated standard error. We establish asymptotically exact
coverage and show that, under mild conditions, adaptive SG
achieves a smaller asymptotic expected volume than SG and
the classical Goodman and Quesenberry--Hurst schemes.
We further show that adaptive SG is nearly optimal compared
to an oracle that knows the underlying distribution, with
the performance gap vanishing as the alphabet size increases. Finally, our experiments demonstrate substantial
finite-sample improvements over SG, particularly for
long-tailed distributions.
\end{abstract}

\section{Introduction}
Consider a distribution $p=(p_1,\ldots,p_k)$ over a finite alphabet $\mathcal{X}=\{1,\ldots,k\}$. Let $X^n$ be a sample of $n$ independent observations from $p$.  In this work we study the basic problem of inferring $p$ from $X^n$. That is, given a sample $X^n$ and a significance level $\alpha\in(0,1)$ we  construct a \textit{confidence region} (CR) $T(X^n)$ that contains $p$ with high probability,
\begin{align}\label{CR}
    \mathbb{P}(p \in T(X^n)) \geq 1-\alpha.
\end{align}
The problem of constructing CRs for discrete distributions has been studied for decades, giving rise to several classical schemes \cite{qh,goodman,sg}. It is of fundamental importance in a variety of disciplines, including information theory, where the underlying distribution is often unknown and must be inferred from a finite sample. \textit{Rectangular confidence regions} (RCRs) are an important special case of (\ref{CR}). An RCR is a Cartesian product of intervals, $T(X^n)=\prod_{u\in\mathcal{X}} I_u(X^n)$, such that
\begin{align}
    \mathbb{P}\left(p_u\in I_u(X^n),\ \forall u\in\mathcal{X}\right)\geq 1-\alpha.
\end{align}
RCRs are particularly appealing due to their interpretability, as they provide explicit lower and upper confidence bounds on the probability of each symbol simultaneously. Indeed, many of the most popular schemes for multinomial inference construct RCRs \cite{qh,goodman,sg}. At a given coverage level $1-\alpha$, a smaller RCR provides a more
precise characterization of the underlying distribution.
Therefore, we evaluate the performance of an RCR in terms
of its expected volume, defined as
\begin{align}\label{volume}
    \mathbb{E}_p(V(T(X^n))) \triangleq
    \mathbb{E}_p\left(\prod_{u\in\mathcal{X}} |I_u(X^n)|\right),
\end{align}
where $|I_u(X^n)|$ denotes the length of the interval associated with symbol $u$.

Perhaps the most popular scheme for constructing RCRs is that of Sison and Glaz (SG) \cite{sg}. One of the main limitations of the SG scheme is that it assigns the same interval length to all symbols, regardless of their empirical frequencies. Consequently, an interval that is sufficiently wide to accommodate the uncertainty in estimating the probability of a frequent symbol may be unnecessarily wide for less frequent symbols.

In this work, we propose an adaptive generalization of the SG scheme, which we refer to as \textit{adaptive SG}. The proposed scheme assigns each symbol a data-dependent interval length, proportional to the estimated standard deviation of its empirical frequency. This way, we adapt the length of each interval to the uncertainty in estimating the corresponding symbol probability. We establish several desirable properties of our proposed method. 
First, we show that adaptive SG asymptotically attains the desired coverage
probability. Second, under mild conditions, it achieves a strictly smaller asymptotic expected volume than SG and the
classical schemes of Goodman~\cite{goodman} and Quesenberry
and Hurst~\cite{qh}. Further, it is nearly optimal under
this criterion, even when compared with an oracle that knows
the underlying distribution $p$ and optimizes each interval
length separately. Lastly, our finite-sample experiments demonstrate that
adaptive SG achieves substantially smaller average volumes
than SG while maintaining the prescribed coverage rates.

\section{Previous Work}\label{previous work}

The problem of constructing RCRs for multinomial proportions
dates back to the work of Quesenberry and Hurst (QH)~\cite{qh},
who proposed to invert Pearson's chi-square test and project
the resulting CR onto each coordinate axis. This construction
may be overly conservative, as the resulting RCR may contain
distributions rejected by the test. Shortly thereafter,
Goodman~\cite{goodman} proposed to apply a Bonferroni correction
to binomial score intervals, assigning a significance level of
$\alpha/k$ to each symbol. Similarly, applying a Bonferroni
correction to the exact Clopper--Pearson intervals~\cite{cp}
guarantees the desired simultaneous coverage for every $n$. Interestingly, both QH and Goodman assign data-dependent
interval lengths. Later works,
including Fitzpatrick and Scott~\cite{fitzpatrick} and
Sison and Glaz~\cite{sg}, consider intervals of equal length.
In particular, the latter has gained considerable popularity
due to its favorable empirical performance~\cite{MayJohnson1997Properties,may}
and its availability in standard statistical software~\cite{sm}.
As our proposed scheme builds upon the SG construction,
we describe it in greater detail.

\subsection{The Sison--Glaz Scheme}

Let $N_u$ denote the number of occurrences of symbol $u\in\mathcal{X}$
in $X^n$ and let $\hat{p}_u=N_u/n$ denote its empirical frequency.
Clearly, $(N_1,\ldots,N_k)\sim\mathrm{Mult}(n,p)$.
Sison and Glaz~\cite{sg} based their construction on
Levin's representation of multinomial probabilities~\cite{levin}.
Specifically, let $V_1,\ldots,V_k$ be independent Poisson
random variables with means $np_1,\ldots,np_k$, respectively.
For every $u\in\mathcal{X}$, let $Y_u$ follow the distribution
of $V_u$ truncated to $[a_u,b_u]$, independently of the
remaining variables. Then,
\begin{align}\label{levin}
    &\mathbb{P}\left(a_u\leq N_u\leq b_u,
    \ \forall u\in\mathcal{X}\right)\nonumber\\
    &=\frac{n!}{n^ne^{-n}}
    \mathbb{P}\left(\sum_{u\in\mathcal{X}}Y_u=n\right)
    \prod_{u\in\mathcal{X}}
    \mathbb{P}(a_u\leq V_u\leq b_u).
\end{align}
This representation follows from the observation that independent
Poisson random variables, conditioned on their sum, follow a
multinomial distribution. Sison and Glaz~\cite{sg} further
applied an Edgeworth expansion to approximate the probability
that $\sum_u Y_u=n$, allowing for an efficient evaluation
of (\ref{levin}).
Now, consider an RCR of the form
\begin{align}\label{SG_RCR}
    I_u(X^n)=\left[\hat{p}_u-\frac{r}{n},
    \hat{p}_u+\frac{r}{n}\right],
\end{align}
where $r$ is a nonnegative integer. For a given significance
level $\alpha$, the objective is to find the smallest $r$
such that
\begin{align}\label{SG_problem}
    &\mathbb{P}\left(p_u\in I_u(X^n),
    \ \forall u\in\mathcal{X}\right)=\nonumber\\
    &\mathbb{P}\left(np_u-r\leq N_u\leq np_u+r,
    \ \forall u\in\mathcal{X}\right)\geq 1-\alpha.
\end{align}
Unfortunately, (\ref{SG_problem}) depends on the unknown
distribution $p$. To overcome this difficulty, Sison and Glaz
replaced $p$ with its empirical estimate $\hat{p}$. Specifically,
let $(N_1^*,\ldots,N_k^*)\sim\mathrm{Mult}(n,\hat{p})$,
conditionally on $X^n$, and define
\begin{align}\label{SG_approx}
    \nu(r)\triangleq
    \mathbb{P}\left(N_u-r\leq N_u^*\leq N_u+r,
    \ \forall u\in\mathcal{X}\mid X^n\right).
\end{align}
This approximation is motivated by the fact that
$(N-np)/\sqrt{n}$ and $(N^*-n\hat{p})/\sqrt{n}$
converge to the same limiting Gaussian distribution.
Using (\ref{levin}), Sison and Glaz approximated $\nu(r)$
and selected an integer $r$ such that
$\nu(r)\leq 1-\alpha<\nu(r+1)$. To account for the
discreteness and skewness of the multinomial distribution,
they further introduced an interpolation factor
$\gamma={(1-\alpha-\nu(r))}/{(\nu(r+1)-\nu(r))}$
and proposed the intervals
\begin{align}\label{SG}
    I_u^{\mathrm{SG}}(X^n)=
    \left[\hat{p}_u-\frac{r}{n},
    \hat{p}_u+\frac{r+2\gamma}{n}\right].
\end{align}
Here and throughout, all intervals are truncated to $[0,1]$.

An interesting property of (\ref{SG}) is that all intervals
have the same length (before truncation),
\begin{align}
    |I_u^{\mathrm{SG}}(X^n)|=\frac{2(r+\gamma)}{n}.
\end{align}
At first glance, this suggests that the length of the SG
intervals decreases at a rate of $O(1/n)$. However, such a
rate is unattainable even in the binary
case~\cite{kontorovich2025distribution}.
The apparent discrepancy is resolved by observing that $r$
itself depends on $n$. As we show in the sequel, under exact
evaluation of (\ref{SG_approx}), $r/\sqrt{n}$ converges in
probability to a positive constant. Consequently, the interval
length decreases at the usual rate of $1/\sqrt{n}$.

A major limitation of the SG scheme is the use of equal-length
intervals for symbols with widely different empirical frequencies.
To put this limitation in perspective, recall the classical
Wald interval for a binomial proportion,
\begin{align}\label{wald}
    \hat{p}_u\pm z_{\alpha/2}
    \sqrt{\frac{\hat{p}_u(1-\hat{p}_u)}{n}},
\end{align}
where $z_{\alpha/2}=\Phi^{-1}(1-\alpha/2)$ and $\Phi$ denotes
the standard normal cumulative distribution function.
The Wald interval adapts to the estimated standard deviation
of $\hat{p}_u$. In contrast, the common interval length
of SG may be overly conservative for symbols with small
variances, resulting in an unnecessarily large RCR.
Interestingly, despite this conservatism, the SG scheme may
still fail to attain the desired simultaneous coverage
probability, particularly when the expected symbol counts
are disparate~\cite{MayJohnson1997Properties,lai}. The limitations of the SG scheme have motivated several
subsequent studies. Glaz and Sison~\cite{gs} introduced a
parametric bootstrap approach to constructing simultaneous
confidence intervals for multinomial proportions and their
functions. May and Johnson~\cite{MayJohnson1997Properties,may}
studied the empirical performance of several classical schemes,
including SG, and highlighted the challenges associated with
a large number of symbols and small expected counts.
These challenges are particularly pronounced in the
large alphabet regime, where the alphabet size $k$
may be comparable to, or even greater than, the sample size $n$.
Several recent works have addressed the construction of
simultaneous confidence intervals in this regime~\cite{lai,marton},
as well as selective inference for the probabilities of
unobserved~\cite{painsky2025unobserved} and frequently
observed symbols~\cite{painsky2026frequent}.
More recently, a data-driven minimax criterion was proposed
for distinguishing between rare and frequent symbols in
the construction of confidence regions~\cite{sokolik2026rare}.

\subsection{Nonrectangular Confidence Regions}

A related line of work considers CRs without imposing a
rectangular structure. For example, concentration bounds
on the relative entropy $D(\hat{p}\Vert p)$ give rise to
finite-sample CRs~\cite{agrawal}. Chafa{\"i} and
Concordet~\cite{chafai} constructed CRs by inverting
multinomial tests based on the probability of the observed
count vector. More recently, Malloy, Tripathy and
Nowak~\cite{malloy} established the optimality of this
construction in terms of the volume of the CR on the
probability simplex, averaged uniformly over all possible
count vectors. Lin et al.~\cite{lin} further studied the
geometry of these regions.

\section{Adaptive Sison--Glaz Confidence Regions}

As discussed in Section~\ref{previous work}, one of the main
limitations of the SG scheme is that it assigns intervals
of equal length to all symbols, regardless of their empirical
frequencies. This raises a natural question: can we generalize
the SG scheme to accommodate symbol-dependent interval lengths,
in the spirit of Wald's confidence interval, while maintaining
the desired simultaneous coverage probability? Specifically, we would like to assign each symbol
$u\in\mathcal{X}$ a confidence interval of the form
\begin{align}\label{adaptive_form}
    \hat{p}_u\pm r
    \sqrt{\frac{\hat{p}_u(1-\hat{p}_u)}{n}},
\end{align}
where $r$ is a common parameter that accounts for the
simultaneous coverage of all symbols. Therefore, our goal is 
to find the smallest $r\geq 0$ such that
\begin{align}
    \mathbb{P}\left(
    \bigcap_{u\in\mathcal{X}}
    \left\{
    |\hat{p}_u-p_u|
    \leq r\sqrt{\frac{\hat{p}_u(1-\hat{p}_u)}{n}}
    \right\}\right)\geq 1-\alpha. \nonumber
\end{align}

As in the original SG scheme, the expression above depends on the unknown distribution
$p$. Therefore, we replace $p$ with its empirical counterpart
$\hat{p}$. Specifically, let $N^*\sim\mathrm{Mult}(n,\hat{p})$
conditional on the observed sample, and let
$\hat{p}_u^*=N_u^*/n$. Rearranging terms, we seek the
smallest $r\geq 0$ such that
\begin{align}\label{studentized}
    \mathbb{P}\left(
    \max_{u\in\mathcal{X}}
    \frac{\sqrt{n}|\hat{p}_u^*-\hat{p}_u|}
    {\sqrt{\hat{p}_u^*(1-\hat{p}_u^*)}}
    \leq r
    \,\middle|\,X^n\right)\geq 1-\alpha.
\end{align}
Here, we adopt the conventions $0/0=0$ and $a/0=\infty$
for $a>0$. The desired multiplier is the $(1-\alpha)$-quantile
of the maximum of $k$ absolute studentized statistics.
This formulation is closely related to the bootstrap
sup-$t$ approach to simultaneous inference~\cite{supt}.

\subsection{An Add-$c$ Correction}

A difficulty arises when a symbol does not appear in the
sample. In this case, $\hat{p}_u=0$ and the corresponding
interval in (\ref{adaptive_form}) reduces to a singleton.
Further, even if a symbol appears in the original sample,
it may not appear in a sample drawn from $\hat{p}$.
Consequently, the denominator in (\ref{studentized}) may
vanish, giving rise to an infinite quantile. To overcome these difficulties, we apply a simple add-$c$
correction. Specifically, for a fixed $c>0$, we add $c$ to both the
number of occurrences and the number of nonoccurrences
of each symbol. That is, 
\begin{align*}
    \tilde{p}_u=\frac{N_u+c}{n+2c},\qquad
    \tilde{p}_u^*=\frac{N_u^*+c}{n+2c}.
\end{align*}
We use the corrected estimate both to center the interval
and to estimate its standard error. Since
\begin{align*}
    \tilde{p}_u-\hat{p}_u
    =\frac{c(1-2\hat{p}_u)}{n+2c},
\end{align*}
the center shifts toward $1/2$. In particular, when
$\hat{p}_u<1/2$, the untruncated interval extends
farther above $\hat{p}_u$ than below it. This is particularly desirable for rarely observed symbols,
whose empirical frequencies and estimated standard errors
may simultaneously underestimate their population
counterparts. As in the original SG scheme, we replace the unknown
distribution $p$ with its empirical counterpart $\hat{p}$
and draw $N^*\sim\mathrm{Mult}(n,\hat{p})$ conditionally
on $X^n$. Accordingly, the estimation error
$\tilde{p}_u-p_u$ is replaced by
$\tilde{p}_u^*-\hat{p}_u$. We therefore seek the smallest
$r\geq 0$ satisfying
\begin{align}\label{studentized_corrected}
    \mathbb{P}\left(
    \max_{u\in\mathcal{X}}
    \frac{\sqrt{n}|\tilde{p}_u^*-\hat{p}_u|}
    {\sqrt{\tilde{p}_u^*(1-\tilde{p}_u^*)}}
    \leq r
    \,\middle|\,X^n\right)\geq 1-\alpha.
\end{align}
Denoting this multiplier by $\hat{r}$, we obtain
\begin{align}\label{adaptive_corrected}
    I_u(X^n)=
    \left[\tilde{p}_u\pm
    \hat{r}\sqrt{\frac{\tilde{p}_u(1-\tilde{p}_u)}{n}}
    \right]\cap[0,1].
\end{align}

\subsection{Computing the Adaptive SG Intervals}

To apply Levin's representation, we express the event in
(\ref{studentized_corrected}) in terms of the counts $N_u^*$.
Let $t=r^2/n$. For each symbol $u$, squaring both sides of
the inequality and rearranging gives
\begin{align*}
    (1+t)(\tilde{p}_u^*)^2
    -(2\hat{p}_u+t)\tilde{p}_u^*+\hat{p}_u^2\leq 0.
\end{align*}
This inequality holds precisely when $\tilde{p}_u^*$ lies
between the roots
\begin{align*}
    a_u^\pm=
    \frac{2\hat{p}_u+t\pm
    \sqrt{t^2+4t\hat{p}_u(1-\hat{p}_u)}}{2(1+t)}.
\end{align*}
Since $N_u^*=(n+2c)\tilde{p}_u^*-c$, the corresponding
integer bounds are
\begin{align}\label{adaptive_bounds}
    L_u(r)&=\max\{0,\lceil(n+2c)a_u^- -c\rceil\},\nonumber\\
    U_u(r)&=\min\{n,\lfloor(n+2c)a_u^+ -c\rfloor\}.
\end{align}
Consequently, (\ref{studentized_corrected}) reduces to
\begin{align}\label{adaptive_levin}
    \mathbb{P}\left(
    \bigcap_{u\in\mathcal{X}}
    \{L_u(r)\leq N_u^*\leq U_u(r)\}
    \,\middle|\,X^n\right)\geq 1-\alpha.
\end{align}
If any count interval is empty or has zero probability,
the probability in (\ref{adaptive_levin}) is zero.
Otherwise, we evaluate this rectangular multinomial
probability using Levin's representation, as in SG.

The probability in (\ref{adaptive_levin}) is nondecreasing
in $r$. Starting with $[0,1]$, we double the upper endpoint
until it satisfies (\ref{adaptive_levin}). We then bisect
the interval until its length is at most $\epsilon$ and
return the feasible upper endpoint. For the asymptotic
analysis, we let $\epsilon$ tend to zero as $n$ increases.

The asymmetry about $\hat{p}_u$ in (\ref{adaptive_corrected})
comes from the add-$c$ correction. We do not interpolate
between successive attainable values of the statistic in
(\ref{studentized_corrected}), since any multiplier below
$\hat{r}$ violates (\ref{adaptive_levin}).
Algorithm~\ref{alg:adaptive_SG} summarizes the scheme.

\section{Theoretical Guarantees}

We now study the theoretical properties of adaptive SG. Throughout this section, we assume a fixed alphabet size
and evaluate the multinomial probabilities in
(\ref{SG_approx}) and (\ref{adaptive_levin}) exactly,
without resorting to the Edgeworth approximation in~\cite{sg}.
We outline the main proof ideas below and defer the complete
proofs to the supplementary material\footnote{Available at
\url{https://amichai.sites.tau.ac.il/supplemental-material}.}.

\subsection{Asymptotic Coverage}

Recall that satisfying (\ref{studentized_corrected})
does not necessarily guarantee (\ref{CR}). Our first
result establishes the asymptotic validity of our
proposed scheme.

\begin{theorem}\label{thm:coverage}
Let $p$ be a distribution with full support over a fixed
alphabet $\mathcal{X}$ of size $k\geq 2$. For every
$\alpha\in(0,1)$ and $c>0$, the adaptive SG confidence
region satisfies
\begin{align}
    \lim_{n\to\infty}
    \mathbb{P}\left(p\in T(X^n)\right)=1-\alpha.
\end{align}
\end{theorem}

The proof follows from the multinomial central limit
theorem. The key observation is that the add-$c$ correction
is asymptotically negligible, since
$|\tilde{p}_u-\hat{p}_u|\leq c/(n+2c)$.
Consequently, the maximum absolute studentized deviation
of $\tilde{p}$ from $p$ and its empirical counterpart in
(\ref{studentized_corrected}) converge to the same
limiting distribution. Hence, $\hat{r}$ converges to
the desired quantile of this distribution, establishing
the result. A similar argument applies to SG, as the
interpolation correction in (\ref{SG}) is also
asymptotically negligible.

\begin{algorithm}[t]
\caption{Adaptive Sison--Glaz}
\label{alg:adaptive_SG}
\begin{algorithmic}[1]
\Require Sample $X^n$, significance level $\alpha$,
          $c>0$,  $\epsilon>0$.
\State Compute $N_u$, $\hat{p}_u$ and $\tilde{p}_u$
       for all $u\in\mathcal{X}$.
\State Find the smallest $\hat{r}$ satisfying
       (\ref{adaptive_levin}) to precision $\epsilon$
       by binary search, using (\ref{adaptive_bounds})
       and Levin's representation.
\State Construct $I_u(X^n)$ according to
       (\ref{adaptive_corrected}) for all $u\in\mathcal{X}$.
\State \Return $\displaystyle
       T(X^n)=\prod_{u\in\mathcal{X}}I_u(X^n)$.
\end{algorithmic}
\end{algorithm}

\subsection{Asymptotic Expected Volume}

Having established the asymptotic coverage of our proposed
scheme, we now turn to its expected volume. Recall that
adaptive SG assigns shorter intervals to symbols with
smaller empirical variances. However, this may come at
the expense of longer intervals for other symbols. It is
therefore natural to ask whether the overall volume of
the resulting RCR decreases. The following theorem answers
this question affirmatively.

Let $T_{\mathrm{SG}}(X^n)$ and $T_{\mathrm{ASG}}(X^n)$
denote the confidence regions constructed by SG and
adaptive SG, respectively.

\begin{theorem}\label{thm:dominance}
Let $p$ be a distribution with full support over a fixed
alphabet $\mathcal{X}$ of size $k\geq 10$. Then, 
\begin{align}\label{volume_dominance}
    \lim_{n\to\infty}
    \frac{\mathbb{E}_p[V(T_{\mathrm{ASG}}(X^n))]}
         {\mathbb{E}_p[V(T_{\mathrm{SG}}(X^n))]}
    \leq 1,
\end{align}
for every
$0<\alpha\leq 0.1$ and $c>0$, with equality if and only if $p$ is uniform.
\end{theorem}

The restriction $k\geq10$ arises from the bounds used
in our proof. Whether the strict improvement extends
to $3\leq k\leq9$ remains open. To understand the intuition
behind Theorem~\ref{thm:dominance}, notice that the common
margin of SG must accommodate the symbol with the largest
standard deviation, whereas the volume of adaptive SG depends
on the geometric mean of the standard deviations. This
suggests that adaptation is particularly beneficial when
the underlying distribution is highly nonuniform. The main
difficulty arises when $p$ is close to uniform.
Our proof reduces the problem to comparing two Gaussian
rectangles of equal volume. We replace the limiting interval
lengths of adaptive SG by their geometric mean and show that
the resulting equal-length rectangle has strictly smaller
coverage whenever $p$ is nonuniform. The key idea is to
continuously transform one rectangle into the other by
linearly interpolating their marginal noncoverage
probabilities. Assuming that the equal-length rectangle
attains the desired coverage, we exploit the multinomial
covariance structure to show that the loss in simultaneous
coverage from shortening some intervals strictly exceeds
the gain from widening the others, yielding a contradiction.
The dominance result does not extend to arbitrary Gaussian
covariance matrices, as demonstrated in the supplementary
material.

\subsection{Comparison with Other Classical Schemes}

We further compare adaptive SG with the classical schemes
of Goodman~\cite{goodman} and Quesenberry and Hurst~\cite{qh}.
Recall that both schemes assign symbol-dependent interval
lengths. Hence, this comparison allows us to examine the
benefit of determining the common multiplier using the
joint distribution of the symbol counts.

\begin{corollary}\label{cor:classical}
Let $p$ be a distribution with full support over a fixed
alphabet $\mathcal{X}$ of size $k\geq 3$. Then, 
\begin{align}
    \lim_{n\to\infty}
    \frac{\mathbb{E}_p[V(T_{\mathrm{ASG}}(X^n))]}
         {\mathbb{E}_p[V(T_M(X^n))]}<1,
\end{align}
for every
$\alpha\in(0,1)$ and $c>0$, where $M\in\{\mathrm{Goodman},\mathrm{QH}\}$.
\end{corollary}

The proof follows by observing that all three schemes
yield asymptotic interval lengths proportional to the
corresponding standard deviations. However, Goodman's
Bonferroni correction and the projection of the
chi-square confidence region in QH both result in
strictly larger asymptotic multipliers than that of
adaptive SG. Interestingly, the improvement holds for
every confidence level, even when $p$ is uniform.

\begin{figure*}[t]
\centering
\includegraphics[width=\textwidth]{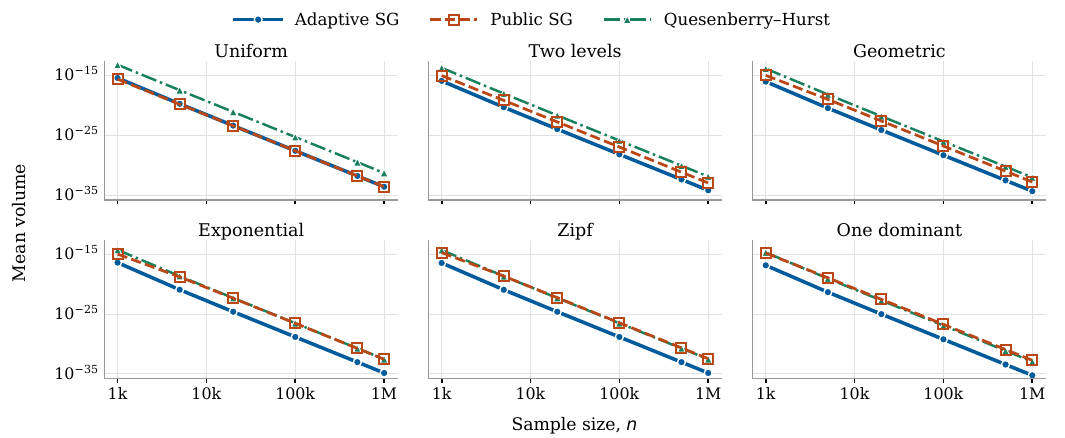}
\caption{Mean volume over $10{,}000$ samples at $k=12$ and
$95\%$ nominal coverage. Both axes are logarithmic.}
\label{fig:comparison}
\end{figure*}

\subsection{Near-Optimality of Adaptive SG}

Having established the asymptotic superiority of adaptive
SG over several classical schemes, we now ask how close
it is to the optimal RCR. Recall that adaptive SG determines
all $k$ interval lengths through a single multiplier.
How much could we gain by optimizing each interval length
separately?

To address this question, we consider an oracle that
knows the underlying distribution $p$ but is restricted
to constructing intervals centered at the empirical
frequencies. Specifically, the oracle assigns each
symbol $u\in\mathcal{X}$ an interval of the form $I_u(X^n)=
    \left[\hat{p}_u\pm{h_u}/{\sqrt{n}}\right]
    \cap[0,1],$
where the parameters $h_u$ may depend on $p$ and $\alpha$.
The oracle seeks to minimize the asymptotic expected
volume of the resulting RCR, subject to the desired
asymptotic coverage probability. Specifically, the oracle solves
\begin{align}\label{oracle_problem}
    &\min_{\{h_u\geq 0\}}
    \prod_{u\in\mathcal{X}}2h_u \\
    &\text{s.t.}\quad
    \lim_{n\to\infty}
    \mathbb{P}\left(
    \bigcap_{u\in\mathcal{X}}
    \left\{
    |\hat{p}_u-p_u|\leq\frac{h_u}{\sqrt{n}}
    \right\}\right)\geq 1-\alpha.\nonumber
\end{align}
The objective is the limiting expected volume scaled by
$n^{k/2}$. Let $T_{\mathrm{O}}(X^n)$ denote the oracle RCR obtained
by solving (\ref{oracle_problem}). Although the oracle centers its intervals at
$\hat{p}_u$, replacing $\hat{p}_u$ by $\tilde{p}_u$ leaves
the limiting coverage constraint unchanged, since
$\sqrt{n}|\tilde{p}_u-\hat{p}_u|\to 0$.

\begin{theorem}\label{thm:oracle}
Let $p$ be a distribution with full support over a fixed
alphabet $\mathcal{X}$ of size $k\geq 3$. Then, for every
$c>0$ and $0<\alpha\leq 0.1$,
\begin{align}\label{oracle_bound}
    1\leq\lim_{n\to\infty}
    \frac{\mathbb{E}_p[V(T_{\mathrm{ASG}}(X^n))]}
         {\mathbb{E}_p[V(T_{\mathrm{O}}(X^n))]}
    <1.58.
\end{align}
For $0<\alpha\leq 0.05$, the upper bound improves to
$1.40$. Further,
\begin{align}\label{oracle_limit}
    \lim_{k\to\infty}\sup_p\lim_{n\to\infty}
    \frac{\mathbb{E}_p[V(T_{\mathrm{ASG}}(X^n))]}
         {\mathbb{E}_p[V(T_{\mathrm{O}}(X^n))]}
    =1,
\end{align}
where the supremum is taken over all distributions with
full support on $k$ symbols.
\end{theorem}

The proof reduces (\ref{oracle_problem}) to a
minimum-volume Gaussian rectangle problem.
We apply \v{S}id\'ak's inequality
\cite{sidak} to upper bound the asymptotic volume of
adaptive SG. To lower bound the oracle volume, we
exploit the multinomial covariance structure through
a Gaussian H\"older inequality~\cite{chen}. We show
that, after enlarging only the two narrowest standardized
intervals, the resulting marginal coverage probabilities
satisfy a product constraint. Jensen's inequality then
yields the desired distribution-independent bound.

Theorem~\ref{thm:oracle} demonstrates that the potential
gain from optimizing all $k$ interval lengths separately,
even with complete knowledge of $p$, is limited. At a
confidence level of $95\%$, the asymptotic expected volume
of adaptive SG is at most $40\%$ larger than the optimum,
regardless of the alphabet size. Moreover, this gap
vanishes as $k$ increases. We emphasize that
(\ref{oracle_limit}) is an iterated limit, where $n$
tends to infinity before $k$.

\section{Experiments}\label{experiments}

Having established the asymptotic advantages of adaptive
SG, we now examine how these translate into finite-sample performance. Our main benchmark is the
original SG scheme, as implemented in
\texttt{statsmodels}~\cite{sm}. We also consider
QH~\cite{qh}, which, like adaptive SG, allows for
symbol-dependent interval lengths.
Additional comparisons with Goodman and Bonferroni-corrected
Clopper--Pearson intervals appear in the supplementary
material. We fix $k=12$, $\alpha=0.05$ and $c=1/2$. For each
distribution and sample size, we apply all schemes to
the same $10{,}000$ independent samples. For adaptive SG,
we evaluate (\ref{adaptive_levin}) numerically.
Figure~\ref{fig:comparison} presents the mean volume
for six distributions: uniform, two-level (six symbols
four times as likely as the others), geometric
($p_u\propto 0.8^{u-1}$), exponential (rate $0.32$,
unit bins with the tail in the last bin), Zipf
($p_u\propto u^{-1.2}$) and one dominant symbol
($p_1=0.6$, remaining mass shared equally).

Among the three schemes in Fig.~\ref{fig:comparison},
SG achieves the smallest mean volume under uniformity,
with an advantage over adaptive SG below $1\%$ at $n=10^6$.
Adaptive SG achieves the smallest mean volume in all
30 nonuniform settings. With one dominant symbol and
$n=20{,}000$, SG's mean volume is approximately $294$
times that of adaptive SG, with coverage of $94.09\%$
and $95.36\%$, respectively. Across the 36 settings,
coverage ranges from $94.09\%$ to $95.45\%$ for SG
and from $94.33\%$ to $95.93\%$ for adaptive SG.
QH is considerably more conservative, with coverage
of at least $99.96\%$.

\section{Conclusion}

We introduce adaptive SG and establish its asymptotic coverage, volume dominance and near-optimality relative to an oracle. Our experiments demonstrate substantial improvements over SG for nonuniform distributions. Extending our analysis to the large-alphabet regime, where $k$ grows with $n$, remains an interesting direction for future work.

\clearpage
\section*{Acknowledgment}
This research was supported by the Israel Science Foundation
(ISF), grant No.~963/21. The authors used ChatGPT to assist in the preparation of
the manuscript, the simplification of proofs, and the
implementation of numerical experiments.

\IEEEtriggeratref{11}
\bibliographystyle{IEEEtran}
\bibliography{bibi}

\end{document}